\documentclass[11pt,a4paper]{article}
\usepackage[utf8]{inputenc}
\usepackage[margin=1in]{geometry}
\usepackage{amsmath,amssymb,amsthm,graphicx}
\usepackage[hidelinks]{hyperref}
\newtheorem{theorem}{Theorem}
\newtheorem{lemma}[theorem]{Lemma}
\newtheorem{proposition}[theorem]{Proposition}
\newcommand{\Cg}{\operatorname{Cg}}
\title{Quotient Equality in Sparsely Presented Finite Ternary
\texorpdfstring{\(\Gamma\)}{Gamma}-Semirings}
\author{
Chandrasekhar Gokavarapu$^{1,2,\ast}$\\[3pt]
Madhusudhana Rao Dasari$^{3,2}$\\[3pt]
Sajani Lavanya Madasi$^{1}$\\[9pt]
\parbox{0.96\textwidth}{\centering\small
$^1$ Department of Mathematics, Government College (Autonomous),\\
Rajahmundry, Andhra Pradesh 533105, India\\[4pt]
$^2$ Department of Mathematics, Acharya Nagarjuna University,\\
Guntur, Andhra Pradesh, India\\[4pt]
$^3$ Department of Mathematics, Government College for Women (Autonomous),\\
Guntur, Andhra Pradesh, India\\[6pt]
$^\ast$ Corresponding author.
\href{mailto:chandrasekhargokavarapu@gmail.com}{chandrasekhargokavarapu@gmail.com}
}}
\date{}
\begin{document}
\maketitle
\begin{abstract}
We study equality modulo generated congruences in finite ternary
\(\Gamma\)-semirings given by sparse tables on singleton inputs.
Singleton translations reduce the problem to Horn closure on
translated seed pairs. For one-output tables with singleton-or-empty
seeds, disjoint-set propagation uses at most \(nq\) pair-context
evaluations, where \(n\) is the number of carrier generators and
\(q\) the number of singleton translations. For arbitrary outputs
and seeds, implicit reachability gives a polynomial-space upper bound.
We prove a complexity threshold for annihilating tables, on which
all nested products vanish. Under singleton-or-empty seeds, the
one-output case is in deterministic logspace, whereas the two-output
case is \(\mathrm P\)-complete under logspace reductions. Hardness
holds with a single singleton--singleton seed and one scalar generator.
The reduction realizes binary-premise Horn rules through translated
equations of width two. Computational checks compare quotient
algorithms with full-carrier closure and independent circuit
evaluation.
\end{abstract}


\section{Introduction}

Let \(T\) be a finite algebra and let \(R\) be a list of pairs of
elements of \(T\). The \emph{quotient-equality problem} asks whether two
given elements \(X,Y\in T\) have the same image in the quotient by the
least congruence containing \(R\). Congruence generation and quotient
construction are standard operations in universal algebra
\cite{burris1981,mckenzie1987}. Their computational cost depends on how
the algebra is presented. In this paper the carrier is
\(T=\mathcal P(B)\) for an explicitly listed finite set \(B\), so the
number of elements is exponential in \(|B|\). The input specifies the
ternary \(\Gamma\)-product by its nonempty values on singleton inputs.
Distributivity determines the product on arbitrary subsets. We measure
complexity in the length of this sparse presentation, the seed
relations, and the query. The output is a single equality decision.

Fixing the scalar sort, one can check product compatibility by varying
one carrier coordinate at a time. This uses the classical criterion
that a congruence is an equivalence relation preserved by the basic
unary translations \cite{freese}. In our setting distributivity gives
a further reduction. Each one-coordinate product translation is a
pointwise union of translations whose fixed arguments are singletons.
The problem therefore reduces to closing the seed pairs under these
singleton translations and computing the join-semilattice congruence
generated by their images.

We prove that two query sets are congruent exactly when they have the
same closure under a family of Horn implications derived from the
translated pairs. When every singleton product has at most one output,
and each side of a seed pair is a singleton or the empty set, every
translated pair remains of the same type. Thus at most
\((|B|+1)^2\) distinct ordered pairs can occur, which gives a
polynomial-time algorithm for arbitrary query subsets. For unrestricted
singleton outputs and arbitrary listed seed pairs, the translation
graph can be explored implicitly, yielding a deterministic
polynomial-space upper bound.

The main result isolates the effect of allowing two outputs.
On annihilating tables, whose outputs cannot occur as carrier inputs
of any nonempty record, no product survives two nested evaluations.
For singleton-or-empty seeds the one-output quotient problem is
in deterministic logspace, and the two-output problem is
\(\mathrm P\)-complete under logspace reductions
(Section~\ref{sec:depth}). The reduction uses a single
singleton--singleton seed. Its translates encode conjunctive
dependencies despite constant translation depth. We also give a
disjoint-set variant of the one-output algorithm and show that
arbitrary seeds yield \(\mathrm P\)-completeness even for zero
product. The general associative two-output problem is
\(\mathrm P\)-hard and belongs to \(\mathrm{PSPACE}\) by these
results.

\subsection{Related work}

\paragraph{Congruence algorithms.}
The Universal Algebra Calculator computes congruence lattices and
factor algebras from finite-algebra data \cite{uacalc}. Specialized
algorithms also exploit the structure of finite lattices
\cite{freese1997}. For semigroups and monoids, Coleman et al.\ develop
Todd--Coxeter methods for congruence computation \cite{coleman2024},
and Anagnostopoulou-Merkouri et al.\ give algorithms for enumerating
finite-index congruences of finitely presented semigroups and monoids
\cite{anagnostopoulou2026}. These works provide points of comparison
for congruence computation. The size parameter in the present paper
is the length of the sparse singleton table and the query data, and
the output is one decision in a specified generated quotient.
Compressed-word algorithms for monoid presentations study a
different input model, in which compression is applied to the query
words \cite{lohrey2006}.

\paragraph{Powerset congruences and Horn closure.}
Bonchi and Pous use congruence closure on a powerset under union as
part of a bisimulation algorithm for nondeterministic automata
\cite{bonchi2013,bonchi2015}. Their work is especially relevant to
the join-semilattice stage of our reduction. The implication
representation used here also connects directly with the literature
on Horn forward chaining and implicational bases
\cite{dowling1984,adaricheva2013,wild2017}. The additional computational
step in our setting is to account for the equations forced by
compatibility with all product translations. Bezem and Coquand prove
a polynomial-time uniform word-problem result for join-semilattices
with one inflationary endomorphism \cite{bezem2022}. In our model the
table induces multiple join-endomorphisms, which can fail to be
inflationary. Their translation of semilattice equations into Horn clauses
is a direct precedent for our operator-free presentation on
nonempty sides. Our closure convention also includes empty
premises.
The contribution here is the width-two realization by a single
translated seed and the resulting complexity classification on
annihilating tables.

\paragraph{Semiring congruences and ternary structures.}
General semiring background is given in \cite{golan1999}. Work on
idempotent and tropical semirings studies prime congruences, polynomial
semiring dimension, and quotients of normal tropical matrix semirings
\cite{joo2018,joodim2018,joo2026,deng2023}. These results illustrate
structural questions that can be asked about semiring quotients. Our
problem begins with a list of generating equations and asks whether
a prescribed equality follows from them. Earlier work on finite
ternary \(\Gamma\)-semirings studies enumeration and classification
\cite{gokavarapu2026}, finite structure and radical theory
\cite{radical2025}, and ideal-theoretic quotients \cite{prime2025}.
Congruence-based quotients also arise in the study of ternary
\(\Gamma\)-semimodules \cite{barr2026}. The focus here is the complexity
of deciding a single equality for a given algebra under a fixed
scalar sort.
\section{Sparse presentation and decision problem}\label{sec:model}

\subsection{Singleton presentation}

Let \(B\) and \(C\) be explicitly listed finite ground sets, with
\(n=|B|\) and \(m=|C|\). Put
\[
T=\mathcal P(B),\qquad \Gamma=\mathcal P(C).
\]
Both sorts use union as addition and the empty set as zero. A product
table is a map
\[
P:B\times C\times B\times C\times B\longrightarrow \mathcal P(B).
\]
We encode \(P\) by listing its nonempty entries. An omitted entry has
value \(\varnothing\). Ground-set elements are represented by binary
indices, and subsets in the input are lists of distinct indices.
Algorithms may convert these lists to bit vectors for internal use.
For a nonnegative integer \(k\), the \emph{\(k\)-output restriction}
requires \(|P(b,c,d,f,e)|\leq k\) for every input tuple.

For \(x,y,z\in T\) and \(\alpha,\beta\in\Gamma\), define
\[
x\alpha y\beta z
=
\bigcup_{(b,c,d,f,e)\in x\times\alpha\times y\times\beta\times z}
P(b,c,d,f,e).
\]
This product preserves union separately in each of its five arguments
and has value \(\varnothing\) whenever one of them is empty. These
properties also determine the product uniquely from \(P\), since each
subset is the union of its singleton subsets. The construction uses
the same union extension as the setwise product in a power semigroup
\cite{howie1995}. Here the table records a set-valued product with
three carrier arguments and two scalar arguments.

\subsection{Associativity and input validation}

We require the three bracketings to agree:
\begin{equation}\label{eq:ternary-gamma-associativity}
(x\alpha y\beta z)\gamma u\delta v
=
x\alpha(y\beta z\gamma u)\delta v
=
x\alpha y\beta(z\gamma u\delta v)
\end{equation}
for all \(x,y,z,u,v\in T\) and
\(\alpha,\beta,\gamma,\delta\in\Gamma\).
Together with the preceding union and zero properties, this identity
specifies the class of ternary \(\Gamma\)-semirings considered here.

Each side of \eqref{eq:ternary-gamma-associativity} preserves union
separately in its nine arguments. Its value is therefore the union of
its values on the corresponding singleton assignments. If an argument
is empty, all three bracketings give the empty set. Consequently,
\eqref{eq:ternary-gamma-associativity} holds on all inputs if and only if
it holds on the \(n^5m^4\) singleton assignments.

For each singleton assignment, evaluation of a bracketing takes one
lookup for the inner product, followed by at most \(n\) lookups for
the outer product. Unions and comparisons of the resulting subsets
can be performed on \(n\)-bit vectors. Even if a lookup scans the
sparse table, the total validation cost is polynomial in the input
length because \(B\) and \(C\) are explicitly listed. The decision
bounds below assume a valid table and account for validation
separately.

\subsection{Generated congruence and query}

We fix the scalar sort \(\Gamma\) and consider equivalence relations
on \(T\). A \emph{congruence} on \(T\) is an equivalence relation
\(\theta\) compatible with union and with every ternary operation
\((x,y,z)\mapsto x\alpha y\beta z\) for fixed
\(\alpha,\beta\in\Gamma\). Equivalently, whenever
\(x\mathrel{\theta}x'\), \(y\mathrel{\theta}y'\), and
\(z\mathrel{\theta}z'\), we have
\[
x\cup y\mathrel{\theta}x'\cup y',
\qquad
x\alpha y\beta z\mathrel{\theta}x'\alpha y'\beta z'
\quad\text{for all }\alpha,\beta\in\Gamma.
\]
This is the usual universal-algebraic notion of congruence for the
signature with union and the scalar-indexed products
\cite{burris1981,mckenzie1987}.

Given a finite list \(R\) of pairs from \(T\times T\), let
\(\Cg_T(R)\) denote the intersection of all congruences containing
those pairs. This intersection exists because the universal relation
is a congruence, and intersections preserve compatibility. The
\emph{quotient-equality problem} takes \(P\), \(R\), and two query
sets \(X,Y\in T\) as input and asks whether
\[
(X,Y)\in\Cg_T(R).
\]
Equivalently, the query asks whether \(X\) and \(Y\) have the same image
in \(T/\Cg_T(R)\). The output is one yes-or-no decision.

In the restricted problem, each side of every pair in \(R\) is a
singleton or the empty set. The query sets \(X\) and \(Y\) remain
arbitrary subsets of \(B\). All complexity bounds are measured in
the total bit length of the ground-set lists, the sparse table, the
seed list, and the query.
\section{Translation closure and the one-output baseline}
\label{sec:baseline}

We first reduce compatibility with the ternary products to
compatibility with a finite family of unary maps. We then express the
remaining join-semilattice congruence by Horn implications. The first
step uses the classical translation criterion for congruences
\cite{freese}. The second is closely related to powerset congruence
closure in automata equivalence \cite{bonchi2013}.

\subsection{Closure under singleton translations}

A \emph{singleton translation} is a unary map \(T\to T\) obtained by
leaving one of the three carrier positions free and fixing the other
two carrier arguments and both scalar arguments to singletons. Let
\(F\) be this family indexed by the free position and fixed arguments.
Different indices can give the same map. There are at most
\[
q=3n^2m^2
\]
such maps, each preserving union and the empty set. Define the
translation closure of the seed list \(R\) by
\[
O=\bigl\{(w(U),w(V)) : (U,V)\in R,\ w\in F^*\bigr\},
\]
where \(F^*\) denotes finite compositions of maps in \(F\), including
the identity. The same composition is applied to both entries of a
pair.

\begin{lemma}\label{lem:orbit}
The least congruence of the join-semilattice \((T,\cup)\) containing
\(O\) is \(\Cg_T(R)\).
\end{lemma}

\begin{proof}
Let \(\theta\) be the least union congruence containing \(O\). For
\(f\in F\), define the pullback relation by
\[
(A,D)\in f^{-1}(\theta)
\quad\Longleftrightarrow\quad
(f(A),f(D))\in\theta.
\]
Since \(f\) preserves union, \(f^{-1}(\theta)\) is a union congruence.
It contains \(O\) because applying \(f\) to both entries of a pair in
\(O\) gives another pair in \(O\). By minimality,
\(\theta\subseteq f^{-1}(\theta)\). Thus \(f\) preserves \(\theta\).

By distributivity, a translation with arbitrary fixed arguments is
a pointwise union of singleton translations. If one of its fixed
arguments is empty, the translation is the constant empty-set map.
Both cases preserve \(\theta\), by union compatibility in the first
case and reflexivity in the second. Replacing the three carrier
arguments one at a time now gives compatibility with every ternary
product at fixed scalars. Since \(R\subseteq O\), this proves
\(\Cg_T(R)\subseteq\theta\).

Conversely, every congruence on \(T\) containing \(R\) is preserved by
all singleton translations and therefore contains \(O\). It is also a
union congruence, so it contains \(\theta\). Applying this to
\(\Cg_T(R)\) proves the reverse inclusion.
\end{proof}

\subsection{Horn closure and quotient equality}

For each \((U,V)\in O\), introduce the implications
\[
U\longrightarrow v \quad (v\in V),
\qquad
V\longrightarrow u \quad (u\in U).
\]
A set \(A\subseteq B\) satisfies an implication \(D\to b\) if
\(D\subseteq A\) implies \(b\in A\). Let \(h(A)\) denote the least
superset of \(A\) satisfying all these implications. It can be
computed by forward chaining, with empty-premise implications
enabled from the start. For background on Horn algorithms and
implicational closure systems, see
\cite{dowling1984,adaricheva2013,wild2017}.

\begin{lemma}\label{lem:horn}
For all \(X,Y\subseteq B\),
\[
(X,Y)\in\Cg_T(R)
\quad\Longleftrightarrow\quad
h(X)=h(Y).
\]
\end{lemma}

\begin{proof}
Equality of closures defines a union congruence because
\[
h(A\cup D)=h\bigl(h(A)\cup D\bigr)
\qquad(A,D\subseteq B).
\]
For each \((U,V)\in O\), the implications give
\(V\subseteq h(U)\) and \(U\subseteq h(V)\). Monotonicity and
idempotence of \(h\) then give \(h(U)=h(V)\). By
Lemma~\ref{lem:orbit}, \((X,Y)\in\Cg_T(R)\) implies
\(h(X)=h(Y)\).

For the converse, write \(\theta=\Cg_T(R)\). Consider a rule
\(U\to v\) arising from \((U,V)\in O\), where \(v\in V\).
Since \(U\mathrel{\theta}V\), compatibility with union gives
\[
U\cup\{v\}\mathrel{\theta}V\cup\{v\}=V.
\]
Hence \(U\mathrel{\theta}U\cup\{v\}\). If the rule fires on a
current set \(A\supseteq U\), adjoining \(A\) to both sides gives
\(A\mathrel{\theta}A\cup\{v\}\). The same argument applies to
the reverse rules and to rules with empty premises. It follows
that \(A\mathrel{\theta}h(A)\) for every \(A\subseteq B\).
If \(h(X)=h(Y)\), transitivity yields \(X\mathrel{\theta}Y\).
\end{proof}

\subsection{Polynomial time for one-output tables}

\begin{theorem}\label{thm:one}
Suppose \(k\leq 1\) and each side of every pair in \(R\) is a
singleton or the empty set. Then quotient equality for arbitrary
query sets \(X,Y\subseteq B\) is decidable in polynomial time in
the sparse input length.
\end{theorem}

\begin{proof}
Put
\[
D_1=\{\varnothing\}\cup\{\{b\}:b\in B\}.
\]
The one-output restriction ensures that every \(f\in F\) maps
\(D_1\) into itself. Store the image of each singleton under each
translation, with the empty set as the default image. These lookup
tables can be initialized in \(O(q(n+1))\) indexed operations. Each
nonempty product entry determines one lookup value for each of
the three choices of free carrier position, so the tables can be
filled by scanning the sparse input.

Run a multi-source breadth-first search from \(R\) on \(D_1^2\),
using the transitions
\[
(U,V)\longmapsto(f(U),f(V)),\qquad f\in F.
\]
The visited vertices are exactly \(O\). There are at most
\((n+1)^2\) vertices and at most \(q\) transitions to examine per
vertex.

Each visited pair yields at most two implications, each with a
premise of size at most one. Store the singleton-premise rules in
adjacency lists indexed by their premise elements and collect the
heads of the empty-premise rules separately. To compute \(h(A)\),
start a queue with \(A\) and these empty-premise heads. Process
each element when it first enters the closure, following all
implications indexed by that element. This computes \(h(X)\)
and \(h(Y)\) in \(O(n+1+|O|)\) indexed operations. Return equality
of the two closures, as justified by Lemma~\ref{lem:horn}.

If \(s\) is the number of listed nonempty product entries, the
total cost, excluding associativity validation, is
\[
O\bigl(s+|R|+n+1+(q+1)(n+1)^2\bigr)
\]
indexed operations. The explicitly listed ground sets ensure that
the array sizes and the bit costs of indexing are polynomial in
the total input length.
\end{proof}
\subsection{Propagation by successful merges}
\begin{proposition}\label{prop:merges}
In the setting of Theorem~\ref{thm:one}, the quotient can be queried
after at most \(nq\) pair-context evaluations, without enumerating
\(O\).
\end{proposition}
\begin{proof}
Regard the \(n+1\) members of \(D_1\) as vertices, and each
singleton translation as a unary map on these vertices. Maintain
a disjoint-set partition. Process the seed equations by merging their
endpoints and enqueue the original endpoints of each successful
merge. For each dequeued pair \((u,v)\), attempt to merge
\(f(u),f(v)\) for every \(f\in F\), again enqueuing only successful
merges.

All merges are forced by the seed equations and compatibility.
For the converse, the final partition is generated by the edges
of the successful merges. For every such edge its images under
each translation are equivalent at termination, whether the
corresponding merge was successful or redundant. Applying a map
along a path of successful edges proves that the final partition is
preserved by that map. Thus the partition contains all orbit pairs and
is the equivalence closure of those pairs on \(D_1\). There are
at most \(n\) successful merges, giving the claimed evaluation bound.

Let \(Z\) be the class of \(\varnothing\). The Horn closure of
\(A\subseteq B\) consists of the elements in \(Z\) and in every
class met by the singletons from \(A\), interpreting a singleton
vertex as its unique element of \(B\). Indeed, an orbit pair
between nonempty singletons gives implications in both directions.
A pair involving the empty vertex activates the entire component
containing that vertex through an empty-premise implication and
singleton-premise implications. Lemma~\ref{lem:horn} therefore
justifies comparing the sets of non-\(Z\) class representatives
met by the two queries.
\end{proof}

The implementation stores only translations with nonempty singleton
images. An omitted translation is constant empty and adds only the
tautological pair \((\varnothing,\varnothing)\). Thus \(q\) in
Proposition~\ref{prop:merges} can be replaced by the number of stored
translations for this implementation.

\section{Complexity beyond the one-output case}\label{sec:two}

The polynomial-time bound in Theorem~\ref{thm:one} comes from
restricting the translation closure to pairs of singletons and empty
sets. For larger outputs or arbitrary seed pairs, we use the full graph
on pairs of subsets. The graph has exponentially many vertices, but
each vertex has a short representation and adjacency can be tested
directly from the sparse product table. This gives a polynomial-space
algorithm without storing the graph or the full implication list.

\begin{proposition}\label{prop:space}
In the sparse presentation of Section~\ref{sec:model}, quotient equality
is decidable in deterministic polynomial space in the total input bit
length. The result allows arbitrary listed seed pairs and arbitrary
singleton product outputs.
\end{proposition}

\begin{proof}
Let \(G\) be the directed graph on \(T^2\) with an edge
\[
(U,V)\longrightarrow (U',V')
\]
whenever \((U',V')=(f(U),f(V))\) for some singleton translation
\(f\in F\). By definition, a pair belongs to \(O\) exactly when it is
reachable in \(G\) from some pair in \(R\), allowing paths of length
zero. A vertex can be represented by two \(n\)-bit vectors, so
\(|T^2|=2^{2n}\).

To test adjacency, enumerate the singleton translations. For each
translation, compute its image on a subset by scanning the sparse
product table and accumulating the applicable outputs in an \(n\)-bit
vector. Compare the two images with the target pair. This procedure
uses polynomial space in the input length.

We apply Savitch's recursive midpoint method \cite{savitch1970} to
this implicit graph. For vertices \(a,b\), let
\(\operatorname{Reach}_{j}(a,b)\) assert that there is a path from
\(a\) to \(b\) of length at most \(2^j\). The base case \(j=0\) tests
whether \(a=b\) or \(a\to b\). For \(j\geq 1\), use
\[
\operatorname{Reach}_{j}(a,b)
\quad\Longleftrightarrow\quad
\exists c\in T^2\,
\bigl(\operatorname{Reach}_{j-1}(a,c)
\land
\operatorname{Reach}_{j-1}(c,b)\bigr).
\]
Every reachable vertex admits a path of length at most
\(2^{2n}-1\), since repeated vertices can be removed. Thus it suffices
to use \(j=2n\). Enumerate the candidate midpoints one at a time and
evaluate the two recursive calls sequentially. There are \(O(n+1)\)
recursion levels, and each frame stores only a bounded number of
vertices and loop indices. The adjacency work space can be reused.
Testing the seeds successively therefore decides membership in \(O\)
in deterministic polynomial space.

It remains to compute the Horn closure \(h(A)\) of a query set
\(A\subseteq B\). Store a current set \(S\), initialized to \(A\).
Scan all pairs \((U,V)\in T^2\) using a \(2n\)-bit counter. For each
pair that belongs to \(O\), perform the updates
\[
S\gets S\cup V \quad\text{if } U\subseteq S,
\qquad
S\gets S\cup U \quad\text{if } V\subseteq S.
\]
These are the two families of implications from
Lemma~\ref{lem:horn}, grouped by premise. The updates include the case
of an empty premise. Repeat the scan until a complete pass leaves
\(S\) unchanged. Each pass that changes \(S\) adds at least one
element of \(B\), so at most \(n\) such passes occur, followed by one
unchanged pass.

Every update preserves \(S\subseteq h(A)\), since \(h(A)\) satisfies
all the implications and contains \(A\). On the final pass, no update
is possible, so \(S\) is itself closed. The minimality of \(h(A)\)
then gives \(S=h(A)\). The algorithm reuses the reachability work
space throughout the scans. Compute \(h(X)\) and \(h(Y)\), compare
their bit vectors, and apply Lemma~\ref{lem:horn}.
\end{proof}

\paragraph{The two-output problem.}
Suppose that each singleton product has at most two outputs and each
side of every seed pair is a singleton or the empty set. A single
translation then sends a singleton to a set of size at most two.
Under composition, however, the next translation acts on the union
of the outputs already obtained. The invariant \(D_1^2\) used in
Theorem~\ref{thm:one} is therefore unavailable. The question is
whether the associativity identities
\eqref{eq:ternary-gamma-associativity} nevertheless impose enough
structure to decide quotient equality in polynomial time under
these restrictions.

A polynomial-time algorithm would need to control the cost of
handling translated relations without relying on a polynomial
bound on their explicit number unless such a bound is proved.
A hardness reduction would need to encode instances by valid
associative tables while preserving the two-output bound and the
seed restriction. An example with exponentially many reachable
pairs would establish a lower bound for explicit enumeration.
A lower bound for quotient equality itself requires a separate
argument.
\subsection{Arbitrary seeds with zero product}

\begin{proposition}\label{prop:zero}
With arbitrary listed seed pairs, quotient equality for the zero
product is \(\mathrm P\)-complete under logspace many-one reductions.
This holds with one scalar generator, singleton query on one side,
and the empty query on the other.
\end{proposition}
\begin{proof}
For the empty product table all products are empty. This table is
associative, and every union congruence is automatically compatible
with its products. The seed pairs alone therefore give the Horn
rules of Lemma~\ref{lem:horn}. Computing the two closures takes
polynomial time, for example by standard forward chaining
\cite{dowling1984}.

For hardness, reduce the monotone circuit value problem, which is
\(\mathrm P\)-complete under logspace reductions
\cite{goldschlager1977}. Use a carrier generator for each gate.
For an input gate \(g\) of value one use the implication
\(\varnothing\to g\). An input of value zero gives no implication.
For an AND gate \(g\) with inputs \(a,b\), use
\(\{a,b\}\to g\). For an OR gate use
\(\{a\}\to g\) and \(\{b\}\to g\).
By induction over the circuit, the closure of the empty set is
exactly the set of gates of value one.

Encode an implication \(A\to g\) by the pair
\((A,A\cup\{g\})\). Its Horn rules recover the given implication
and add only tautologies. For the output gate \(t\), the query
\((\varnothing,\{t\})\) has a positive answer exactly when \(t\)
lies in the closure of \(\varnothing\). The ground sets, empty
product table, and seed and query lists can be emitted using
logarithmic work space, since each gate gives a constant number of
records. This proves hardness.
\end{proof}

The reduction uses seeds containing nonsingleton sides. Its conclusion
applies to the arbitrary-seed variant.

\section{A complexity threshold at depth two}\label{sec:depth}

The general upper bound in Proposition~\ref{prop:space} allows
arbitrarily long translation words. To isolate the effect of output
width from the cost of exploring such words, we consider tables whose
products annihilate further products. We first characterize their
reachable relations and then prove a complexity threshold within this
class.

\subsection{Annihilating tables and finite translation depth}

For a singleton table \(P\), let \(A_P\subseteq B\) be the set of carrier
indices occurring in the three carrier positions of nonempty table
records. Let \(W_P\subseteq B\) be the union of the outputs of all
records. We call \(P\) \emph{annihilating} when
\(A_P\cap W_P=\varnothing\). This support condition can be checked
directly on the sparse input. It implies that any nonempty inner
product has all its elements in \(W_P\), so an outer product using
it in any carrier position is empty. All three bracketings in
\eqref{eq:ternary-gamma-associativity} therefore agree. The same
argument shows that the composition of any two singleton translations
is the constant empty map. Conversely, if \(a\in A_P\cap W_P\),
one nonempty record produces \(a\), and another uses \(a\) in a
carrier position. Fixing the other arguments in each record yields
two singleton translations whose composition is nonempty on a
singleton. It also gives a nonempty nested product. Thus the
support condition characterizes the tables with all nested products
empty, or equivalently all length-two translation words empty.

\begin{lemma}\label{lem:bounded-depth}
Fix \(d\geq1\). On tables for which every word of length \(d\)
in singleton translations is the constant empty map, quotient equality
is decidable in polynomial time, with arbitrary listed seed pairs
and arbitrary singleton output sizes.
\end{lemma}
\begin{proof}
Let \(F'\) be the translations with at least one nonempty singleton
image, and put \(q'=|F'|\). Every other translation is the constant
empty map. Since each translation preserves the empty set, words
of length at least \(d\), and words using a constant empty
translation, contribute only the pair
\((\varnothing,\varnothing)\). This pair contributes no Horn rules.
Thus it suffices to evaluate at most
\[
|R|\sum_{j=0}^{d-1}(q')^j
\]
word and seed combinations, where the term at \(j=0\) counts the
identity. A nonempty table record contributes at most three
indexed translations to \(F'\), so \(q'\leq 3s\) if \(s\) is the number of
nonempty records. For fixed \(d\), the number of combinations is
polynomial and each image can be evaluated in polynomial time.
Apply Lemmas~\ref{lem:orbit} and~\ref{lem:horn} and use finite
Horn forward chaining \cite{dowling1984}.
\end{proof}

The condition in Lemma~\ref{lem:bounded-depth} has a polynomial-time
test for fixed \(d\). Form the directed graph on \(B\) with an arc
\(a\to b\) when some singleton translation maps \(\{a\}\) to a
set containing \(b\). A directed walk of length \(d\) gives a nonempty
composition on its starting singleton by choosing a translation for
each arc. Conversely, a nonempty composition on a singleton
gives such a walk by tracing one output backwards through the
union expansions. Thus the condition holds exactly when there is
no directed walk of length \(d\). Acyclicity of this graph alone
gives a bound dependent on \(|B|\). The enumeration bound in the
lemma is polynomial for fixed \(d\).

\subsection{From binary-premise implications to small equations}

For a finite family of implications \(A\to g\) on a ground set
\(V\), a subset \(S\subseteq V\) is closed when \(A\subseteq S\)
implies \(g\in S\) for each rule. An equation \((U,V')\) of
subsets induces the two groups of implications of
Lemma~\ref{lem:horn}. A set satisfies both groups exactly when
\[
U\subseteq S\quad\Longleftrightarrow\quad V'\subseteq S.
\]
The following construction lets every generated equation have at
most two elements on either side.

\begin{lemma}\label{lem:width-two}
A family of Horn implications with premises of size at most two
can be encoded by equations of width at most two, adding at most
one new element per binary-premise rule. The projections of the
closed sets of the resulting equations onto the original ground
set are exactly the closed sets of the original rules.
\end{lemma}
\begin{proof}
An empty-premise rule uses
\(\varnothing=\{g\}\), and a unary rule \(a\to g\) uses
\(\{a\}=\{a,g\}\). For a binary rule \(\{a,b\}\to g\), introduce
a private element \(h\) and use
\begin{equation}\label{eq:binary-gadget}
\{a,b\}=\{a,h\},
\qquad
\{h\}=\{b,g\}.
\end{equation}
The second equation forces membership of \(h\) to be equivalent
to membership of both \(b\) and \(g\). With this substitution, the
first equation says
\[
(a\in S\text{ and }b\in S)
\quad\Longleftrightarrow\quad
(a\in S\text{ and }b\in S\text{ and }g\in S),
\]
which is precisely the original implication. Since auxiliary
elements are private, any closed set of the original implication
family extends to a closed set of the equations by adding \(h\)
exactly when it contains both \(b\) and \(g\). Conversely every
closed set of the equations restricts to a closed set of the
original rules. The two assertions follow.
\end{proof}

\subsection{Realization by one singleton seed}

\begin{lemma}\label{lem:selector}
Let \(\mathcal E=((U_i,V_i))_{i=1}^\ell\) be equations on a set
\(W\), with \(|U_i|,|V_i|\leq k\). There is an annihilating table
with one scalar generator, at most \(2\ell\) nonempty records,
and a single seed \((\{p\},\{p'\})\) such that the Horn closure
on subsets of \(W\) induced by that seed is exactly the closure
of \(\mathcal E\).
\end{lemma}
\begin{proof}
Adjoin pairwise distinct fresh carrier generators
\(p,p',z,t_1,\dots,t_\ell\) to \(W\). With scalar generator
\(c\), give the table entries
\[
P(p,c,t_i,c,z)=U_i,qquad
P(p',c,t_i,c,z)=V_i,
\]
omitting empty values and making all other entries empty. The
inputs in nonempty records are disjoint from \(W\), and all
outputs lie in \(W\). Hence the table is annihilating. A singleton
translation sends the seed to \((U_i,V_i)\) when the first
carrier position is free and the other carrier positions are
fixed to \(t_i,z\). All other translations give an empty pair:
neither \(p\) nor \(p'\) occurs in the second or third position
of any nonempty record. Any second translation on a generated
pair gives the empty pair. Thus the only nontrivial Horn rules
come from the original seed and the equations in \(\mathcal E\).
The original seed contributes \(p\to p'\) and \(p'\to p\),
which cannot fire starting from a subset of \(W\). Closure on
\(W\) therefore agrees with the intended one.
\end{proof}

\subsection{The one-output and two-output thresholds}

\begin{theorem}\label{thm:two-complete}
Quotient equality for annihilating two-output tables is
\(\mathrm P\)-complete under logspace many-one reductions. Hardness
holds with one scalar generator, one singleton--singleton seed
pair, and query \((\varnothing,\{t\})\). Consequently the general
associative two-output problem under the singleton-or-empty seed
restriction is \(\mathrm P\)-hard.
\end{theorem}
\begin{proof}
Membership on the annihilating class follows from
Lemma~\ref{lem:bounded-depth} with \(d=2\). For hardness, use the
monotone circuit value problem \cite{goldschlager1977}. Encode the
circuit as definite Horn rules with premises of size at most two
by the construction in Proposition~\ref{prop:zero}. Its output gate
\(t\) has value one exactly when it belongs to the least closed set.
Replace the rules by the width-two equations in
Lemma~\ref{lem:width-two}, and realize those equations by the
table in Lemma~\ref{lem:selector}. The projection property
ensures that \(t\) belongs to the closure of the empty set
for the resulting quotient exactly when the circuit accepts.
By Lemma~\ref{lem:horn}, this is equivalent to the stated query
having a positive answer.

Each circuit gate contributes a bounded number of rules,
equations, new generators, and table records. Give the fresh
generators identifiers based on their gate index and role,
and list the records by rescanning the circuit. The required
counters and indices have logarithmic length. This gives a
logspace many-one reduction to valid annihilating tables.
\end{proof}

\begin{theorem}\label{thm:one-log}
On annihilating one-output tables with singleton-or-empty seeds,
quotient equality is decidable in deterministic logspace.
\end{theorem}
\begin{proof}
Form the undirected graph on
\(D_1=\{\varnothing\}\cup\{\{b\}:b\in B\}\) with one edge
for each seed and for each of its singleton translates. All
longer words yield the trivial empty pair. The edge relation
can be computed in logspace by scanning the seeds and translation
descriptors, holding only the two endpoints and the
singleton images. Each image is empty or a singleton and can
be found by a scan of the table. Thus the adjacency representation
can be supplied to an undirected reachability algorithm by
logspace recomputation. Undirected reachability is in
deterministic logspace \cite{reingold2008}.

For each \(b\in B\), test whether its component meets \(X\) or
the empty vertex, by testing reachability to each candidate
successively. Repeat for \(Y\). The tests use logarithmic
space, reusing the work area. By the component characterization
in Proposition~\ref{prop:merges}, the two queries are equal in
the quotient exactly when the membership decisions agree for
every \(b\).
\end{proof}

Theorems~\ref{thm:two-complete} and~\ref{thm:one-log} give a
conditional complexity separation at the same translation depth:
a logspace algorithm for the stated two-output class would imply
\(\mathrm L=\mathrm P\). Only the first translation step contributes nontrivial
equations, so the \(\mathrm P\)-hardness comes from conjunctive closure
of the generated equations. It supplies no superpolynomial time
lower bound for the general associative case. More broadly, for
each fixed \(d\geq2\), the associative two-output class restricted
by Lemma~\ref{lem:bounded-depth} is \(\mathrm P\)-complete with
singleton-or-empty seeds, since it contains the hard instances
from Theorem~\ref{thm:two-complete}.

\subsection{Normal form and the cost of a single seed}
\label{sec:normal-form}

The realization argument also gives a normal form for the
annihilating class. In an arbitrary input to this class, start with
the equations in the seed list and append their images under the
stored singleton translations. Delete tautologies, including the
empty pair. For singleton-or-empty seeds and output bound two,
every equation in the resulting list has width at most two.
Lemma~\ref{lem:bounded-depth} shows that the original query is
exactly an equality query for this list. Conversely,
Lemma~\ref{lem:selector} realizes any such list with one
singleton--singleton seed, preserving every query on the original
ground set. Auxiliary selectors appear only as fixed arguments
of table records.

\begin{proposition}\label{prop:normal-form}
On annihilating tables, quotient equality with singleton-or-empty
seeds and output bound \(k\in\{1,2\}\) is logspace equivalent to
quotient equality for a list of width-\(k\) union equations on a
free finite join-semilattice with zero. The reduction back to
tables uses one scalar generator and one singleton--singleton
seed pair.
\end{proposition}
\begin{proof}
By a width-\(k\) union equation we mean a pair of subsets of the
generator set, with at most \(k\) generators on each side.
To produce the equation list, stream the seeds and scan all
singleton translations for each seed. On a singleton, an image
is obtained by looking up one table record. For an empty side,
the output is empty. Each image therefore occupies at most
\(k\) generator indices, so the two sides of an equation can
be computed and emitted using logarithmic work space. The
ground set and the two queries are copied unchanged.
Lemma~\ref{lem:orbit} proves correctness because translations
of length at least two yield only the empty pair.

In the reverse direction index the fresh markers and selectors
of Lemma~\ref{lem:selector} after the original ground set. Emit
up to two entries for every equation, as specified in that
lemma. This requires only an equation counter and the current
endpoints. The seed and scalar generator are fixed by the
construction. The closure restricted to the original generators
is preserved, which proves equivalence for any two query sets.
\end{proof}

The equivalence specifies the source of the complexity threshold.
For width one, each nontrivial equation joins two components of
the generator graph, with the zero vertex treated separately.
For width two, the equations in \eqref{eq:binary-gadget}
can already express binary-premise implication. In particular,
the \(\mathrm P\)-complete case occurs with both translation depth
and seed count bounded.

For a single singleton--singleton seed, there is also a direct
construction of the equation list. A nonempty table entry can
contribute to an image of either seed endpoint only when one of
its carrier arguments equals that endpoint. Scan the nonempty
entries and group these contributions by the translation
descriptor, keeping one slot for each endpoint. A descriptor
with only one filled slot gives an equation with an empty side.
Only translations found in the scan can produce a nontrivial
translated equation. The scan contributes at most three records
per table entry when the seed endpoints are distinct, one for
each possible carrier position. Sorting and grouping the
descriptors gives an \(O((s+1)\log(s+2))\) comparison bound
in terms of the nonempty entry count \(s\). Once the list has
been built, Horn closure costs linear time in the size of that
list and the generator set using premise counters
\cite{dowling1984}. This bound concerns indexed operations on
generator identifiers, and reading the ground sets and queries
adds their input cost. The procedure carries over to
singleton-or-empty seeds by using a permanently empty slot
when one endpoint is empty.

\section{Associative test families}\label{sec:examples}

We construct two families of valid product tables from finite
semigroups. The first provides one-output instances. The second
allows two outputs while retaining a common semigroup description of
all three bracketings. We use the standard associative multiplication
of finite semigroups \cite{howie1995}.

\subsection{One-output tables from finite semigroups}

Let \(S\) be a nonempty finite semigroup, and take \(B=C=S\).
Define the singleton table by
\[
P(b,c,d,f,e)=\{bcdfe\},
\qquad b,c,d,f,e\in S,
\]
where juxtaposition denotes multiplication in \(S\). Every entry
has exactly one output. On singleton inputs, each bracketing in
\eqref{eq:ternary-gamma-associativity} evaluates to the singleton
containing the same ordered ninefold product in \(S\).
Associativity on arbitrary subsets follows from the singleton
validation criterion in Section~\ref{sec:model}.

A concrete family is obtained by taking \(S\) to be the cyclic group
of order \(r\), with multiplication written additively. In this case,
a singleton table entry contains the sum of its five indices modulo
\(r\). Varying \(r\) gives instances with \(r\) carrier generators
and \(2^r\) carrier elements. These instances satisfy the product
hypothesis of Theorem~\ref{thm:one}.

\subsection{Two-output tables from fibres}

Let \(\pi:B\to S\) be a surjection onto a nonempty finite semigroup
such that each fibre has size one or two. Set \(C=S\), and define
\[
P(b,c,d,f,e)
=
\pi^{-1}\bigl(\{\pi(b)c\pi(d)f\pi(e)\}\bigr).
\]
The output is a nonempty fibre of size at most two. For \(x\subseteq B\),
write \(\pi(x)=\{\pi(b):b\in x\}\). If products of subsets of \(S\)
are interpreted setwise, the union extension of the singleton table is
\[
x\alpha y\beta z
=
\pi^{-1}\bigl(\pi(x)\alpha\pi(y)\beta\pi(z)\bigr).
\]
Indeed, each summand in the union defining the product is the fibre
over one element of the setwise product on the right.

On singleton inputs, each inner product in
\eqref{eq:ternary-gamma-associativity} is the full fibre over the
corresponding fivefold product. Its image under \(\pi\) is the
singleton containing that product. The outer product therefore gives
the full fibre over the corresponding ninefold product in \(S\).
All three bracketings give the same fibre by associativity in \(S\).
The singleton validation criterion extends the identity to arbitrary
subsets.

For a reproducible family, take \(S\) to be the cyclic group of
order \(r\), choose a subset \(D\subseteq S\), and set
\[
B=(S\times\{0\})\cup(D\times\{1\}),
\qquad
\pi(s,i)=s.
\]
The parameters \(r\) and \(|D|\) determine the number of base elements
and doubled fibres, respectively. Every \(s\in D\) occurs as the
projection of a two-output entry. For example, take the first
carrier input to be \((s,0)\), and take the two scalar inputs and
the remaining projected carrier inputs to be \(0\). Thus \(D\ne
\varnothing\) gives tables that attain the two-output bound.

\subsection{Role in the experiments}

The first family tests the one-output baseline. The second tests
whether the implementation handles translations whose images contain
two elements. If \(F_s=\pi^{-1}(\{s\})\), then a singleton
translation sends a singleton to some \(F_t\) and sends \(F_s\) to
a single fibre, because all elements of \(F_s\) have the same
projection. It also preserves the empty set. Hence every translated
pair arising from singleton-or-empty seeds lies in a set of at most
\[
\bigl(|B|+|S|+1\bigr)^2
\]
ordered pairs, counting all singletons, all full fibres, and the
empty set. The fibre family therefore provides a two-output test
with a polynomial bound on the number of reachable pairs.
\subsection{Sparse tables from matrix units}\label{sec:matrix-units}

Let \(M_r=\{0\}\cup\{E_{ij}:1\leq i,j\leq r\}\) be the semigroup
of matrix units with zero. Its multiplication is
\(E_{ij}E_{kl}=E_{il}\) if \(j=k\), and zero otherwise, with zero
absorbing. Use \(C=M_r\setminus\{0\}\) and let \(\pi:B\to C\)
be surjective with fibres of size at most two. Use the fibre formula
above when the fivefold product lies in \(C\) and set the entry
to the empty set when it is zero. This table is associative.
For each singleton assignment, an inner zero makes that entire
bracketing empty and forces the full ninefold product to be zero.
For a nonzero inner product the outer evaluation has the value
associated to the full ninefold product, with an empty value if the
outer multiplication gives zero. All three evaluations therefore
agree by associativity of matrix multiplication.

For undoubled fibres, the full singleton index set has size
\(r^{10}\), and precisely \(r^6\) entries are nonempty: a nonzero
fivefold product is specified by a chain of six matrix indices.
With doubled fibres, the number of nonempty entries is between
\(r^6\) and \(8r^6\), since each chain allows at most two choices
at each of the three carrier positions. The table density is thus
\(O(r^{-4})\). As in the preceding fibre construction, translates
of singleton-or-empty seeds have both coordinates among the
singletons, fibres, and the empty set. This family tests sparse
storage and zero outputs under a polynomial orbit bound.

\section{Constructed instances for verification}\label{sec:worked}

The reduction of Section~\ref{sec:depth} gives test instances whose
answers can be checked by evaluating the circuit independently of
the quotient algorithm. We describe the small example and the two
families used in the notebook. The matrix-unit controls from
Section~\ref{sec:matrix-units} serve a different purpose: they test
sparse storage with nonzero nested products.

\subsection{A three-gate example}

Take the circuit with true input gates \(a,b\) and output gate
\(g=a\land b\). Its equation list consists of
\[
 \varnothing=\{a\},\qquad
 \varnothing=\{b\},\qquad
 \{a,b\}=\{a,h\},\qquad
 \{h\}=\{b,g\}.
\]
In the table of Lemma~\ref{lem:selector} these four equations use four
selectors and six nonempty records. For example, the third selector
has output \(\{a,b\}\) on \(p\) and \(\{a,h\}\) on \(p'\);
the fourth has output \(\{h\}\) on \(p\) and \(\{b,g\}\) on \(p'\).
The single seed identifies \(\{p\}\) and \(\{p'\}\). Its first
translation therefore generates all four equations. Starting from the
empty set, the first two equations supply \(a,b\), the third supplies
\(h\), and the fourth supplies \(g\). Thus the query
\((\varnothing,\{g\})\) is positive.

If \(b\) is changed to a false input, the second equation is omitted.
Now the set \(\{a\}\) satisfies all the remaining implications and
contains the empty set. It excludes \(g\), giving an explicit
negative witness. The two tables have the same carrier output bound
and both are annihilating. This checks that the rule realizing an AND
gate needs both premises even though the only seed has singleton sides.

\subsection{Scaling and oracle checks}

For a circuit with \(N\) gates, write \(A\) for the number of
AND gates with distinct inputs. There are at most \(A\) auxiliary
elements. Each gate produces at most two equations, and each equation
produces at most two nonempty table records. The realization therefore
has at most \(4N\) records and \(4N+3\) carrier generators. These
bounds concern the stored table. Enumerating the carrier would
already require \(2^N\) subsets because every original gate gives
a separate carrier generator.

The chain family uses one fixed true input and a second input whose
value determines the answer. Each later gate is an AND of the fixed
input and the previous gate. A true instance propagates membership
along the chain. A false instance retains a long list of implications
that cannot derive the output from the given facts. The mixed family
uses seeded AND and OR gates with earlier gates as inputs. Its last
gate combines the previous gate with a constant to give a specified
true or false output. Evaluating the circuit supplies an oracle
for every gate, so the tests can detect incorrect intermediate
memberships even when the final answer happens to agree.

The depth-two implementation lists only the identity and one-step
images of the seed. It discards each Horn rule whose head is already
contained in its premise. For each remaining nonempty premise,
it stores a counter and indexes the rule by the atoms of that premise.
When a new atom is inserted, every counter indexed by it is decremented
once. A zero counter activates the corresponding head. Facts are
inserted before propagation. This implementation is a direct
forward-chaining procedure \cite{dowling1984}. It is compared with
the general orbit-and-Horn implementation on the same tables.

\section{Computational verification and experiments}\label{sec:experiments}

\subsection{Independent verification}

The reproducibility package implements the orbit-and-Horn algorithm
and the one-output algorithm of Proposition~\ref{prop:merges}.
For the small instances, an independent checker enumerates the full
carrier and starts with the partition generated by the seed pairs.
In each pass it compares the outputs of union and all fixed-scalar
products on coordinatewise equivalent arguments, using the partition
at the start of the pass. It merges any two outputs found to differ in
that partition. This process stops at the least congruence: every
merger is forced, and a pass with no changes certifies compatibility.

We ran the verification suite locally. It checked all query pairs on
small cyclic and fibre instances, with multiple seed lists and both
implementations where applicable. The suite also checks singleton
associativity, empty arguments, and positive and negative
zero-product entailment examples. All 2178 recorded answer comparisons
passed. The full-carrier checker is restricted to tiny instances
because it enumerates subsets in both sorts.

\subsection{Benchmark protocol and measurements}

The benchmark compares methods on identical input and query lists.
It uses cyclic tables and the matrix-unit construction of
Section~\ref{sec:matrix-units}. For each instance the script records
the ground-set sizes, nonempty entry count, seed count, bit length
under its documented JSON wire encoding, number of pair-context
evaluations, and the number of visited pairs under retained contexts.
Contexts that map every singleton to the empty set are omitted.
They can contribute only the tautological empty pair, so the recorded
count may be one smaller than the full translation orbit. It measures
preprocessing and the batch of ten queries separately. Each method
is run three times and the table reports medians. The timing includes
Python allocation tracing. Peak memory in the CSV means peak traced
Python allocations during preprocessing and queries, excluding instance
generation. It is distinct from process memory.

\begin{table}[htbp]
\centering
\caption{Local smoke benchmarks. Horn denotes orbit enumeration with
Horn closure, and Merge denotes one-output merge propagation.
A dash marks the absence of explicit orbit enumeration.}
\label{tab:smoke}
\small
\resizebox{\linewidth}{!}{\begin{tabular}{lrrrrlrrr}
\hline
Family & \(r\) & Doubled & Entries & Orbit & Method & Eval. & Build (ms) & Queries (ms) \\
\hline
Cyclic & 2 & 0 & 32 & 4 & Horn & 192 & 0.530 & 0.033 \\
Cyclic & 2 & 0 & 32 & -- & Merge & 96 & 0.378 & 0.041 \\
Cyclic & 2 & 1 & 108 & 6 & Horn & 648 & 1.418 & 0.038 \\
Cyclic & 2 & 2 & 256 & 6 & Horn & 1152 & 3.526 & 0.040 \\
Matrix & 2 & 0 & 64 & 10 & Horn & 1280 & 2.093 & 0.050 \\
Matrix & 2 & 0 & 64 & -- & Merge & 512 & 1.387 & 0.055 \\
Matrix & 2 & 1 & 125 & 11 & Horn & 2200 & 4.280 & 0.141 \\
Matrix & 2 & 2 & 216 & 11 & Horn & 3168 & 5.932 & 0.054 \\
Matrix & 3 & 3 & 1728 & 21 & Horn & 45360 & 105.396 & 0.818 \\
Cyclic & 6 & 3 & 26244 & 14 & Horn & 122472 & 535.726 & 0.561 \\
\hline
\end{tabular}
}
\end{table}

All applicable method comparisons on the benchmark query batches
agreed. Table~\ref{tab:smoke} reports a small local run for
reproducibility and implementation checks. In particular, the matrix-unit
examples separate the nonempty table size from the full singleton
index space. Their orbits still satisfy the polynomial bound of
Section~\ref{sec:examples}, so these runs provide measurements on
controlled families.

\subsection{Google Colab reproduction}

The self-contained notebook can be opened in Google Colab and run
in a fresh runtime. It runs the same verification and benchmark
scripts, records its runtime metadata, and produces the raw CSV and
the corresponding LaTeX table. The included measurements were
generated locally. A Colab run should be reported with its own
environment and measurements.

\subsection{Depth-two reduction experiments}\label{sec:depth-results}

\newcommand{\DepthInstances}{72}
\newcommand{\DepthGateChecks}{6,048}

The extended notebook generates chain and mixed circuits at sizes
\(8,16,32,64,128,256\). For each family and size it runs three
seeded instances for each of the two output values. The quotient
algorithm uses the circuit-to-table reduction of
Section~\ref{sec:depth}. A separate topological evaluation of
the circuit supplies the expected membership of each original gate
in the closure of the empty set. We also compare both quotient
implementations on three nonempty starting sets. The local run
checked \DepthInstances{} depth-two instances and
\DepthGateChecks{} gate membership decisions, with agreement on
all comparisons.

\begin{figure}[htbp]
\centering
\includegraphics[width=\linewidth]{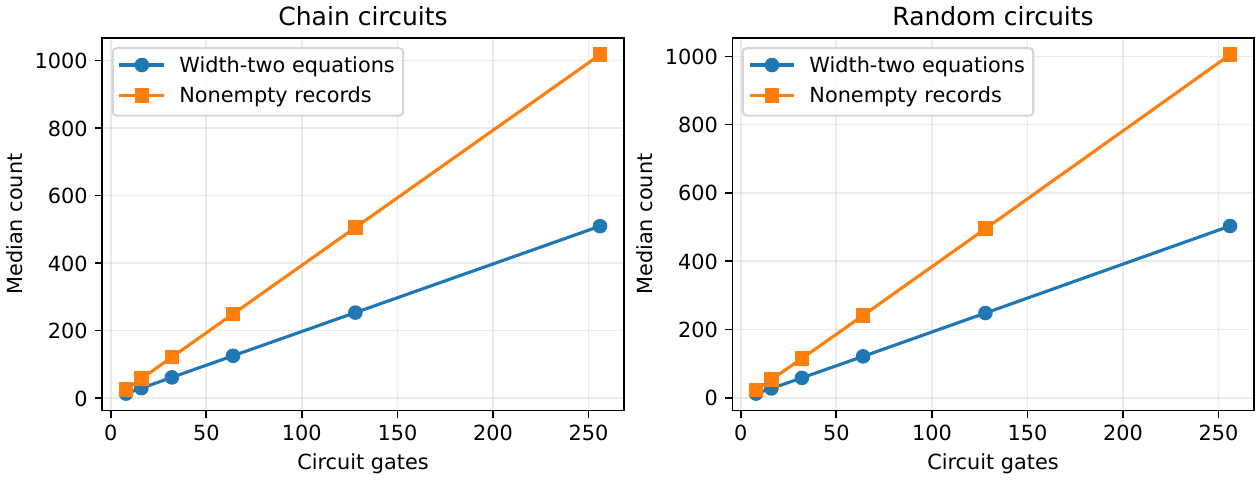}
\caption{Median numbers of equations and nonempty records by circuit
size. Each plotted value uses six instances, with three of each
output value.}
\label{fig:encoding-counts}
\end{figure}

Figure~\ref{fig:encoding-counts} reports the number of equations
and nonempty table records generated from these circuits. The
counts test the size of the reduction in the explicit sparse
encoding. The family-dependent differences reflect the frequency
of binary-premise rules and the number of records skipped for
empty sides.

\begin{figure}[htbp]
\centering
\includegraphics[width=\linewidth]{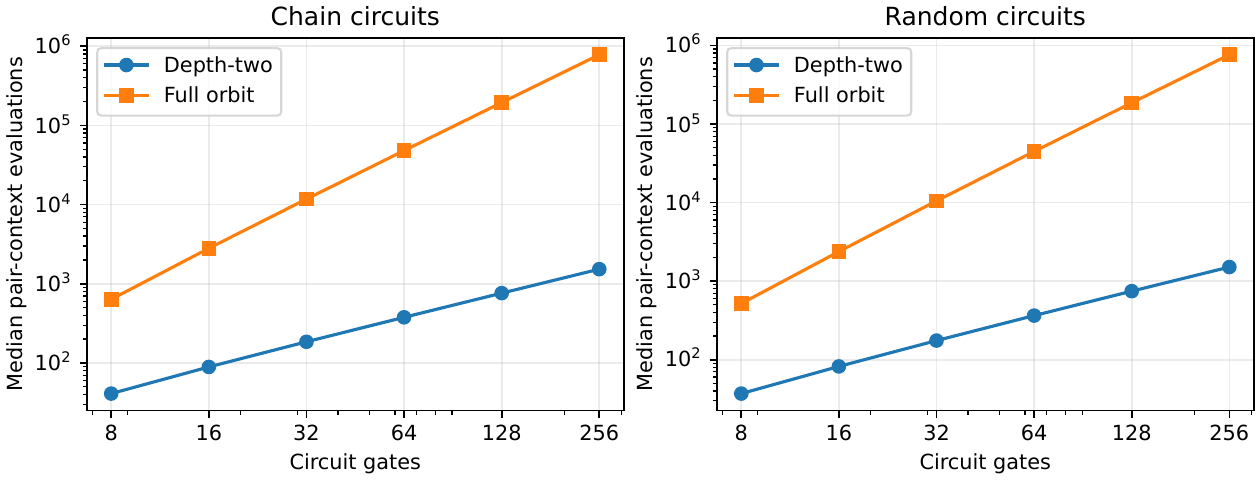}
\caption{Median pair-context evaluations on logarithmic axes.
The depth-two method excludes the second and subsequent
translation steps by Lemma~\ref{lem:bounded-depth}.}
\label{fig:context-evaluations}
\end{figure}

Figure~\ref{fig:context-evaluations} compares preprocessing work
measured as pair-context evaluations. The full-orbit implementation
applies each stored context to every visited pair, including pairs
whose images are empty. The depth-two implementation applies the
stored contexts only to the seed. Because there is one seed, its
evaluation count is exactly the number of stored contexts.
These counts expose the effect of using the annihilation property
without requiring direct timing comparisons across runtimes.

\subsection{Threats to interpretation}

The exact checks and the scaling suite use different oracles.
On very small tables the reference algorithm tests
compatibility directly on the full algebra. In the larger
depth-two suite, the circuit oracle checks the restriction of
the closure to original gates. It gives no reference answer
for the fresh selectors or markers. The additional agreement
tests between the two quotient implementations check the
closure on the augmented carrier for selected starting sets.
These checks share the representation of singleton
translations, whereas the full-carrier tests use the
five-argument product.

The benchmark families have bounded translation depth or polynomially
bounded orbits. Their operation counts do not predict runtime on general
associative tables. Preprocessing and closure timings are reported
separately in the CSV.

\subsection{Operation counts at selected sizes}

Table~\ref{tab:depth-counts} gives the underlying counts at three
sizes. For each individual instance, the full-orbit count is the
product of the number of stored contexts and the number of
visited pairs. The depth-two count is the number of stored contexts.
Hence their ratio equals the number of visited pairs on that
instance. The tabulated medians are taken separately and need not
satisfy the same product identity.

\begin{table}[htbp]
\centering
\caption{Median structural counts from the depth-two suite. Counts
cover positive and negative queries with the same circuit family
and size.}
\label{tab:depth-counts}
\resizebox{\linewidth}{!}{\begin{tabular}{lrrrrr}
\hline
Family & Gates & Records & Orbit & Depth evaluations & Full evaluations \\
\hline
Chain & 32 & 121.5 & 63.5 & 185 & 11748 \\
Chain & 128 & 505.5 & 255.5 & 761 & 194436 \\
Chain & 256 & 1017.5 & 511.5 & 1529 & 782084 \\
Random & 32 & 115 & 60 & 175 & 10500 \\
Random & 128 & 495 & 250 & 745 & 186250 \\
Random & 256 & 1005 & 505 & 1510 & 762550 \\
\hline
\end{tabular}
}
\end{table}

For the chain construction, every non-input gate has two distinct
predecessors. Each such gate contributes two equations with
nonempty sides, hence four nonempty table records. The true and
false versions differ by one input fact, which accounts for the
half-integer median of the record count. The mixed family can
generate unary rules, and repeated predecessor choices can shorten
an AND premise. It therefore gives a different mix of equations at
the same gate count. The notebook also tests the
projection identity of Lemma~\ref{lem:width-two} exhaustively on the
sixteen assignments to the three original atoms and the auxiliary
atom.

\section{Discussion}\label{sec:discussion}

On annihilating tables, one translation step generates the nontrivial
equations, and conjunctive Horn closure accounts for the
\(\mathrm P\)-hardness in Theorem~\ref{thm:two-complete}.
General associative tables admit translation words of unbounded
length. The remaining question is whether their translated equations
can be represented compactly enough to decide quotient equality in
polynomial time.

\section*{Code and data availability}
The supplementary archive includes the Python implementation, a
reproducible notebook, the generated benchmark data, and the scripts
used to produce the numerical tables and figures.
\bibliographystyle{plain}
\bibliography{references}
\end{document}